\documentclass[acmsmall, nonacm]{acmart}

\AtBeginDocument{%
  }

\usepackage{array}
\usepackage{tabulary}
\usepackage{multirow}
\usepackage{enumitem}

\newcolumntype{K}[1]{>{\centering\arraybackslash}p{#1}}

\begin{document}

\title{Towards a Critical Pedagogy for AI Literacy}

\author{James Weichert}
\email{jpw@cs.washington.edu}
\orcid{0009-0008-6977-1029}
\affiliation {
    \institution{University of Washington}
    \city{Seattle}
    \country{USA}
}

\author{Benjamin Charles Germain Lee}
\email{bcgl@uw.edu}
\orcid{0000-0002-1677-6386}
\affiliation {
    \institution{University of Washington}
    \city{Seattle}
    \country{USA}
}

\author{Naomi Alterman}
\email{naomila@cs.washington.edu}
\orcid{0000-0003-0392-3890}
\affiliation {
    \institution{University of Washington}
    \city{Seattle}
    \country{USA}
}

\renewcommand{\shortauthors}{Weichert et al.}

\begin{abstract}

This paper interrogates the framing implicit in many undergraduate AI literacy curricula that increased AI adoption is inevitable and desirable. By repositioning these assumptions as explicit objects of discussion, we invite and seek to learn from the myriad viewpoints—held by students, educators, and end-users alike—that involve deep skepticism of AI’s purported benefits and the critical refusal of some or all forms of AI. We proffer that this population comprises an important constituency for the `AI curriculum', and emphasize that their technological skepticism deserves pedagogies that embrace their attitudes and values. Our work deepens existing literature by concretizing the application of critical pedagogy and critical refusal to this context. We propose specific curricular constraints and interventions to address the intellectual and rhetorical blind spots often found in AI classrooms. By asking, ``What would it look like for an AI literacy course to empower and enable interested students in their active resistance of AI?'' we imagine pedagogies that are intellectually welcoming, engaging, and useful for all students, regardless of their disposition toward AI.

\end{abstract}



\keywords{critical AI literacy, critical pedagogy, technoskepticism}

\maketitle



\section{Introduction}

As uses of artificial intelligence (AI) abound, so too do the calls to integrate the teaching about and with AI into the college curriculum \cite{annapureddy_generative_2025, weichert_scoping_2026, hackl_ai_2026}. Many formulations are encapsulated in conceptions of AI \emph{literacy}, which includes the `critical', `ethical', and/or `responsible' evaluation and application of AI technologies. Indeed, the movement towards a \emph{critical} literacy of AI \cite{long_what_2020, veldhuis_critical_2025, holmes_critical_2025, weichert_scoping_2026, baer_when_2026, li_reorienting_2026, paljor_preparing_2026, allen_cap_2026}, where critical implies ``an intellectual stance of skepticism'' \cite{ko_it_2020}, is one with which we align. Yet it must also be noted that many proposals for AI literacy, even ones with a `critical' lens, make the assumption that adoption of AI in some (moderated) circumstances is inevitable \cite{li_reorienting_2026}. The implied focus of many interventions is \emph{how} to use AI (`responsibly', `ethically', `effectively'), without stopping to first question \emph{whether} AI should be used (in particular scenarios, at particular scales, or at all) and \emph{what place} the future has for those who reject it (in part or wholesale, for moral reasons or for practical ones). Consequently, students are left with the impression that a future full of AI is unavoidable and incontestable, mirroring a common framing from large AI companies whose overriding goal is to expand their base of reliant AI users \cite{404media_ai_addiction_2026}. Not only does such a framing make clear to prospective students that the perspective (most) valued in AI literacy courses is that of AI enthusiasm, but it also implies to prospective instructors that to teach AI literacy, one must endorse some degree of (appropriate) AI use. We question the robustness of the criticality of AI literacy approaches when those most critical of the technology feel the least welcome in these courses. 

This paper serves as a challenge—for us as authors and for the computing education community at large—to imagine approaches to critical AI literacy that have, as an explicit goal, the inclusion of students who are deeply skeptical of AI, or who refuse the use of AI altogether. In other words:

\begin{itemize}
    \item[RQ] \emph{What would it take for an AI literacy course to be inviting to and useful for all students across a spectrum of AI dispositions, from refusal to enthusiastic daily use?}
\end{itemize}

Such a framing does not require turning away students who are curious or enthusiastic about AI and its uses, nor does it set a rhetorical goal for the course to persuade students to use AI \emph{less}. A truly critical curriculum is one that is open and engaging to all students, and likewise one that seeks to bring differing perspectives, experiences, and dispositions into the conversation.

We proceed by contextualizing our perspectives within broader literature on critical AI literacy, critical pedagogy, and technoskepticism. We then outline a taxonomy of student dispositions toward AI literacy. Building on these dispositions—and our own positionalities as educators—we propose in Section \ref{sec:critical-pedagogy} specific considerations and actions for educators to orient towards critical AI pedagogy.

\section{Related Work}

Although AI as an area of study in computing is well established, a more recent focus on student AI \emph{literacy} has been motivated by the growing ubiquity of commercial AI technologies \cite{long_what_2020}. Conceptualizations have developed alongside calls for `critical' computing \cite{ko_it_2020}; efforts to concretize AI education in K-12 settings \cite{touretzky_envisioning_2019}; and mounting evidence  of the material, labor, and data extraction that undergirds AI systems \cite{crawford_anatomy_2018, zuboff_age_2019, gray_ghost_2019, crawford_atlas_2021}. Long and Magerko's \cite{long_what_2020} often-cited definition of \emph{AI literacy} thus centers the ability to ``critically evaluate AI technologies.'' In recent AI literacy frameworks, however, `\emph{critical} literacy' is positioned as co-equal to `functional literacy' \cite{gu_ai_2025}, tied to the `critical analysis' of AI outputs \cite{annapureddy_generative_2025}, or interlinked with notions of critical thinking \cite{hackl_ai_2026}. 

By contrast, scholarship that explicitly centers \emph{critical} AI literacy \cite{veldhuis_critical_2025, holmes_critical_2025, paljor_preparing_2026, baer_when_2026, li_reorienting_2026} questions the purpose and framing of prevailing approaches to AI education. For example, Li and Mroziak \cite{li_reorienting_2026} warn of a danger that literacy efforts ``in effect prioritize industry demands over community concerns,'' if ``critiques are only permissible when they are not in conflict'' with the prevailing orientation to AI. Instead, a critical stance requires beginning with the `Question Zero' of whether AI should be used at all \cite{li_reorienting_2026}, and centering ``critical reflection, student agency, and inquiry'' \cite{baer_when_2026}. Recent work by Allen and Heels \cite{allen_cap_2026} uses the terminology ``Critical AI Pedagogy'' in the computing education context; we extend this notion to a holistic interrogation of positionality (of students as well as instructors) and the centering of the `Question Zero' that we undertake here. Likewise, further work is needed to actualize abstract pedagogical recommendations, especially given ``financial constraints, sociopolitical pressures, and logistical difficulties'' of teaching \cite{li_reorienting_2026}. 

To this end, we also draw from theoretical work on critical pedagogy. Tracing its origins to the work of Paulo Freire \cite{freire_pedagogy_2000} and bell hooks \cite{hooks_teaching_1994}, critical pedagogy encourages the ``coming to voice'' of students as they begin to ``think critically about the self and identity in relation to [their] political circumstance'' \cite{hooks_teaching_1994}. In relation to computing, this orientation encourages the understanding of social relations, power dynamics, and ``how tools expand or limit opportunities for the advancement of critical thought'' \cite{salac_how_2025}. While recent work in computing education \cite{salac_how_2025, allen_cap_2026, johnson_integrating_2026, mayhew_critical_2023} has explicitly integrated elements of critical pedagogy, the context-dependent nature of critical pedagogy \cite{giroux_critical_2020} provides further justification for a closer evaluation of its merits in AI literacy education. 

Similarly, critical (AI) refusal advocates for the purposeful and nuanced rejection of AI use, drawing from critical traditions in library science \cite{fox_librarian_against, fox_ACRL, garcia_no_2022}. This emerging lens for (dis)engaging with AI demonstrates alternative possibilities within professional and personal practices, pushing back against notions of inevitability \cite{crawford_atlas_2021}. AI refusal foregrounds learning that does not require (or even encourage) engagement with AI tools, especially commercial ones. Instead, learning \emph{about} AI systems and tools operates in service of student agency and even resistance \cite{fox_ACRL, li_reorienting_2026}.

\section{Positionality Statements}

The positions we articulate here are informed by our perspectives, experiences, and backgrounds as postsecondary educators who teach in  computer science and informatics programs at a large public university. All three authors are deeply critical of the widespread use of AI and its myriad associated implications, yet we are simultaneously engaged in building and teaching curricular content about AI and its impacts. At heart, we are computer scientists and information scholars \emph{because} of our deep skepticism toward AI's ingratiation, not in spite of it. We offer this paper as an additional perspective towards ongoing discussions of AI (literacy) curricula, while acknowledging that it represents one of \emph{many} valuable contributions. As designers of new courses, we know that the gap between `best practices' in the literature and the realities of teaching in trying times are significant. To borrow from Paljor et al. \cite{paljor_preparing_2026}, we write ``as a participant in, rather than an external critic of'' AI literacy efforts, challenging our disciplines and ourselves through careful reflection.   

\section{A Taxonomy of Student AI Literacy Dispositions}\label{sec:taxonomy}

Broadly, one can segment students and their relationship to AI across two axes, one describing their \emph{disposition} (i.e. attitudes) towards AI and the other describing their \emph{engagement} with curricular content about AI. In quadrants I and II of Table \ref{tab:taxonomy}, we find students whose disposition towards AI can be described as generally positive. These students are typically targeted through existing AI courses. Conversely, the second row situates students with broadly negative dispositions towards AI. Because of self-selection in coursework, we hypothesize that many existing opportunities tend to foster classroom cohorts with similar (perceived) dispositions. In \emph{addition} to these courses, we see effective critical AI pedagogy requiring interaction \emph{across} dispositional boundaries. AI literacy courses, especially those that explicitly welcome students regardless of attitudes towards AI, may help achieve this mix of dispositions, drawing in students from quadrants II and IV in particular.

\begin{table*}[]
    \centering
    \caption{A taxonomy of students based on disposition toward AI and level of engagement}\label{tab:taxonomy}
    \small
    \label{tab:interventions}
    \begin{tabular}{p{0.25\linewidth}p{0.2\linewidth}p{0.2\linewidth}}
         & \textbf{Not Engaged} & \textbf{Engaged} \\
        \toprule
        \textbf{Positive Disposition} & (I) \emph{curious} & (II) \emph{enthusiastic}   \\
        \textbf{Negative Disposition} & (III) \emph{avoidant} & (IV) \emph{critical} \\
        \bottomrule

    \end{tabular}
    
\end{table*}

\section{Critical Pedagogy for AI Literacy}\label{sec:critical-pedagogy}

The emphasis on critical \emph{pedagogy}, as opposed to critical AI \emph{literacy}, is intentional, reflecting our conviction—drawing from Freire \cite{freire_pedagogy_2000} and hooks \cite{hooks_teaching_1994}—that criticality arises through an \emph{orientation} towards teaching and learning, not curricular content alone. This requires careful examination of the perspectives of teachers and learners, and the clear articulation of pedagogical goals. To this end, below we outline specific considerations that have influenced our own course design for AI literacy classes, centered around the themes of \textit{provenance}, \textit{power}, and \textit{possibility} (Table \ref{tab:themes}).

\subsection{Addressing Provenance of Data and Compute}

There is a tradition in computing education of teaching \emph{about} a technology (e.g. AI) by having students \emph{build} a simplified implementation of that technology (e.g. a neural network). This is an approach with which we do not categorically disagree. But when the very technology about which students are learning is so deeply implicated in the exploitation of labor, data, and natural resources, any use of that technology in the classroom must be measured and justified. If not, the implication that AI \emph{must} be used (regularly) to engage in the course risks turning away students with negative dispositions towards AI, who constitute an important population in the AI literacy classroom.

\paragraph{Rightsizing AI model use} We encourage instructors to start with the smallest-sized AI model which allows for the desired demonstration or learning outcome. An open-weight model small enough to run locally on a student's machine or hosted by departmental servers may suffice for a vast majority of contexts. Even higher-order AI principles such as hallucination and alignment can be demonstrated with open source models run on free cloud computing platforms \cite{weichert_exploring_2026}. Rightsizing model sizes is also an important engineering lesson in terms of cost, system simplicity, and system (in)scrutability. Sometimes, even `unplugging' AI from a course activity might be the best choice.

\paragraph{Accounting for AI resource footprints}
For models of all scales, increased transparency can be rendered by quantifying the electricity and water consumption involved in the training and inference of model(s) used in class. Accurate consumption figures are often inscrutable by design, as AI providers obscure the true (economic, environmental, and social) costs of their products. Beyond back-of-the-envelope calculations, another option involves hosting open weight AI models locally and using data about power consumption to estimate finer-grained carbon footprints. 

\paragraph{Fair use of classroom example data}
Likewise, the data and labor involved in the training of models can be made more explicit for students, both through investigation of the data-gathering and annotation practices of AI companies, and through the choice of example data for use in class activities. For example, in designing lab assignments for one of our AI literacy courses, we made the deliberate decision to source example data only from sources in the public domain or written by ourselves, seeing this as a more justifiable consent model for data to be ingested by an AI system.

\begin{table*}[]
    \centering
    \caption{A structuring of curricular considerations across the themes of provenance, power, and possibility}\label{tab:relationships}
    \small
    \label{tab:themes}
    \begin{tabular}{p{0.3\linewidth}p{0.3\linewidth}p{0.3\linewidth}}
        \toprule
         \textbf{Provenance} & \textbf{Power} & \textbf{Possibility}  \\
        \midrule
        Rightsizing AI model use & Between student and instructor & Valuing human interaction \\
        \hline 
        Accounting for AI footprint & Between employee and employer & Imagining alternative futures \\
        \hline
        Fair use of classroom data & Between extracted and extractor & Addressing agency, refusal \\
        \bottomrule

    \end{tabular}
    
\end{table*}

\subsection{Analyzing Power Structures}

AI is situated within a network of relationships that braid together users, developers, financiers, political authorities, and extractive supply chains \cite{crawford_atlas_2021}. Classrooms are not immune to these networks, as observed by Freire \cite{freire_pedagogy_2000} and later scholarship  \cite{kearsley_educational_1998, crawford_atlas_2021, weichert_scoping_2026, li_reorienting_2026}. Instead of ignoring classroom power dynamics, critical pedagogy demands that these relationships become explicit objects of inquiry. 

\paragraph{Between student and instructor}

The most immediate classroom power imbalance is that between the student and the instructor, which can create an inherent incentive for students to align their values and opinions with those implied by the curriculum. More subtly, the classroom's terms of inquiry and discussion may preclude the articulation of the student's true position. In fostering classroom environments and relationships that do not foreclose non-dominant viewpoints, we can draw from education in religious studies, where scholarship suggests that students appreciate instructors sharing their own beliefs, but \emph{only} to the extent that it situates the teacher in relationship to their pupils and not as an \emph{ongoing and integral} part of their teaching \cite{fancourt_dailogical_2007}.

\paragraph{Between employee and employer} As the job market for graduates becomes more competitive than it once was, tensions between existing computing curricula and industry demands for maximal AI acquiescence become more pronounced. We reject a one-sided relationship between academia and industry that views undergraduate programs as only valuable to the extent they prepare students on the latest tools and trends in software engineering. Instead, we believe that our classrooms must prepare students more holistically, valuing intellectual integrity and maintaining a place for principled opposition to these tools. To this end, functional appraisals of AI's efficacy \textit{in} the workplace must be coupled with sociotechnical appraisals of AI's effects \textit{on} (workers in) the workplace. We should interrogate the rhetoric of productivity and efficacy through broader lenses, including those from science and technology studies and labor studies.

\paragraph{Between resource-holder and resource-extractor}

One of the most omnipresent power relationships in a resource-constrained world is between the \textit{holders} of needed resources and the \textit{extractors} who need said resource. The physical electronics that facilitate the development and use of AI rely on cheap access to materials located in and mined by people predominantly in the Global South \cite{hao_empire_2025, crawford_atlas_2021, gray_ghost_2019, perrigo_inside_2026}. AI model behavior is trained using often invisible data work of data labeling and response evaluation carried out by humans \cite{catanzariti_global_2021, muldoon_poverty_2025, dzieza_laid-off_2026, dal_map}. A critical approach to AI literacy rejects the rhetoric of the `magic' of AI. Instead, it ties the benefits of AI to the cost of the materials, labor, and data that enable it. At a local level, resource extraction also takes place when a user consents to the use of their data in exchange for access to AI platforms. As such, consent and agency should be emphasized as tools of criticality, empowerment, and resistance.

\subsection{Imagining (Human-Centered) Possibilities}

We conclude by looking forward, imagining possibilities for \emph{human}-centered AI literacy education:

\paragraph{Valuing human interaction.} Emphasizing \emph{human} social interactions—between instructor and students, between classmates, with community members—is more important than ever, as (AI) technology threatens to mediate an increasing share of  teaching and learning. These analog interactions need \emph{more} classroom time, not less. Critical pedagogy for AI literacy starts and ends with people, echoing Meredith Broussard's emphatic conclusion that ``humans are the point'' \cite{broussard_artificial_2018}.  

\paragraph{Imagining alternative futures.} Given widespread feelings of resignation amid the perceived inevitability of AI encroachment, we emphasize the importance of re-claiming agency and developing AI literacy curricula that imagine alternative futures, including non-technological ones. Speculative writing and emphasis on collective action offer promising avenues for engagement here.

\paragraph{Addressing agency and refusal.} Within the context of AI literacy, we understand refusal as a key component for students to assert agency over AI. Classrooms provide a place of possibility to counter technodeterminist rhetoric by foregrounding refusal and its forms of dialectical engagement.

\section{Conclusion}

Our contribution here is a challenge to take the many credible concerns about (generative) AI seriously, especially in the teaching about AI and its effects on our world. Building on a growing scholarship on critical AI literacy, we outline specific considerations that have shaped our own curricular design and which we hope will be of value to other educators. We are guided by the goal of developing critical pedagogies that can fashion courses welcoming to students across the spectrum of dispositions towards AI, and in which students (and instructors) critical of AI can find educational value and community. Most radically, we imagine what it would take to teach AI as an object of critical evaluation instead of a tool on which to be trained. Could it be possible for a student to take a course on critical AI literacy and \emph{not} have to use generative AI at all themselves?

\bibliographystyle{ACM-Reference-Format}
\bibliography{references}

@book{crawford_atlas_2021,
	address = {New Haven},
	title = {Atlas of {AI}: Power, Politics, and the Planetary Costs of Artificial Intelligence},
	isbn = {9780300209570},
	shorttitle = {Atlas of {AI}},
	publisher = {Yale University Press},
	author = {Crawford, Kate},
	year = {2021},
}

@book{hao_empire_2025,
	address = {New York City},
	title = {Empire of {AI}: dreams and nightmares in {Sam} {Altman}'s {OpenAI}},
	isbn = {9780593657508},
	shorttitle = {Empire of {AI}},
	publisher = {Penguin Press},
	author = {Hao, Karen},
	year = {2025},
}

@inproceedings{gu_ai_2025,
	address = {Charlottesville USA},
	title = {{AI} {Literacy} in {K}-12 and {Higher} {Education} in the {Wake} of {Generative} {AI}: {An} {Integrative} {Review}},
	isbn = {9798400713408},
	shorttitle = {{AI} {Literacy} in {K}-12 and {Higher} {Education} in the {Wake} of {Generative} {AI}},
	url = {https://dl.acm.org/doi/10.1145/3702652.3744217},
	doi = {10.1145/3702652.3744217},
	language = {en},
	booktitle = {Proceedings of the 2025 {ACM} {Conference} on {International} {Computing} {Education} {Research} {V}.1},
	publisher = {ACM},
	author = {Gu, Xingjian (Lance) and Ericson, Barbara J.},
	month = aug,
	year = {2025},
	pages = {125--140},
}

@article{annapureddy_generative_2025,
	title = {Generative {AI} {Literacy}: {Twelve} {Defining} {Competencies}},
	volume = {6},
	issn = {2691-199X, 2639-0175},
	shorttitle = {Generative {AI} {Literacy}},
	url = {https://dl.acm.org/doi/10.1145/3685680},
	doi = {10.1145/3685680},
	language = {en},
	number = {1},
	journal = {Digital Government: Research and Practice},
	author = {Annapureddy, Ravinithesh and Fornaroli, Alessandro and Gatica-Perez, Daniel},
	month = mar,
	year = {2025},
	pages = {1--21},
}

@book{freire_pedagogy_2000,
	address = {New York},
	edition = {30th anniversary ed},
	title = {Pedagogy of the oppressed},
	isbn = {9780826412768},
	language = {eng},
	publisher = {Continuum},
	author = {Freire, Paulo},
	year = {2000},
}

@article{baer_when_2026,
	title = {When {Is} {Critical} {AI} {Literacy} {Critical}? {Critical} {AI} {Literacy} {Discourse} and {Principles} of {Critical} {Pedagogy}},
	volume = {74},
	copyright = {https://www.crossref.org/license},
	issn = {1559-0682},
	shorttitle = {When {Is} {Critical} {AI} {Literacy} {Critical}?},
	url = {https://muse.jhu.edu/article/992003},
	doi = {10.1353/lib.2026.a992003},
	language = {en},
	number = {4},
	journal = {Library Trends},
	author = {Baer, Andrea},
	month = may,
	year = {2026},
	pages = {742--759},
}

@article{garcia_no_2022,
	title = {No! {Re}-imagining {Data} {Practices} {Through} the {Lens} of {Critical} {Refusal}},
	volume = {6},
	issn = {2573-0142},
	url = {https://dl.acm.org/doi/10.1145/3557997},
	doi = {10.1145/3557997},
	language = {en},
	number = {CSCW2},
	journal = {Proceedings of the ACM on Human-Computer Interaction},
	author = {Garcia, Patricia and Sutherland, Tonia and Salehi, Niloufar and Cifor, Marika and Singh, Anubha},
	month = nov,
	year = {2022},
	pages = {1--20},
}

@inproceedings{li_reorienting_2026,
	address = {Chicago , IL , USA},
	title = {Reorienting {Critical} {AI} {Literacy}: {A} {Community}-{Rooted} {Praxis} of “{Resisting} {AI}”},
	isbn = {9798400725104},
	shorttitle = {Reorienting {Critical} {AI} {Literacy}},
	url = {https://dl.acm.org/doi/10.1145/3796496.3811782},
	doi = {10.1145/3796496.3811782},
	language = {en},
	booktitle = {Proceedings of the 2026 {Conference} on {Research} on {Equity} and {Sustained} {Participation} in {Engineering}, {Computing}, and {Technology}},
	publisher = {ACM},
	author = {Li, Shuhan and Mroziak, Jordan},
	month = jun,
	year = {2026},
	pages = {179--186},
}

@article{ko_it_2020,
	title = {It Is Time for More Critical {CS} Education},
	volume = {63},
	issn = {0001-0782, 1557-7317},
	url = {https://dl.acm.org/doi/10.1145/3424000},
	doi = {10.1145/3424000},
	language = {en},
	number = {11},
	journal = {Communications of the ACM},
	author = {Ko, Amy J. and Oleson, Alannah and Ryan, Neil and Register, Yim and Xie, Benjamin and Tari, Mina and Davidson, Matthew and Druga, Stefania and Loksa, Dastyni},
	month = oct,
	year = {2020},
	pages = {31--33},
}

@article{weichert_scoping_2026,
	title = {Scoping the {AI} {Curriculum}: {Key} {Competencies} for {Future} {AI} {Practitioners}},
	volume = {6},
	issn = {2730-5953, 2730-5961},
	shorttitle = {Scoping the {AI} curriculum},
	url = {https://link.springer.com/10.1007/s43681-026-01021-6},
	doi = {10.1007/s43681-026-01021-6},
	language = {en},
	number = {2},
	journal = {AI and Ethics},
	author = {Weichert, James and Eldardiry, Hoda},
	month = apr,
	year = {2026},
	pages = {173},
}

@inproceedings{long_what_2020,
	address = {Honolulu HI USA},
	title = {What is {AI} {Literacy}? {Competencies} and {Design} {Considerations}},
	isbn = {9781450367080},
	shorttitle = {What is {AI} {Literacy}?},
	url = {https://dl.acm.org/doi/10.1145/3313831.3376727},
	doi = {10.1145/3313831.3376727},
	language = {en},
	booktitle = {Proceedings of the 2020 {CHI} {Conference} on {Human} {Factors} in {Computing} {Systems}},
	publisher = {ACM},
	author = {Long, Duri and Magerko, Brian},
	month = apr,
	year = {2020},
	pages = {1--16},
}

@inproceedings{paljor_preparing_2026,
	address = {Chicago , IL , USA},
	title = {Preparing for {Compliance} or {Critical} {Participation}? {Ethics} and {AI} {Literacy} in {Computing} {Education}},
	isbn = {9798400725104},
	shorttitle = {Preparing for {Compliance} or {Critical} {Participation}?},
	doi = {10.1145/3796496.3811753},
	language = {en},
	booktitle = {Proceedings of the 2026 {Conference} on {Research} on {Equity} and {Sustained} {Participation} in {Engineering}, {Computing}, and {Technology}},
	publisher = {ACM},
	author = {Paljor, Yeshi and Proctor, Chris and Xing, Grace (Yaxin) and Decker, Adrienne},
	month = jun,
	year = {2026},
	pages = {206--212},
}

@inproceedings{weichert_exploring_2026,
	address = {Madrid Spain},
	language = {en},
	booktitle = {Proceedings of the 31st {ACM} {Conference} on {Innovation} and {Technology} in {Computer} {Science} {Education} {V}. 2},
	publisher = {ACM},
	month = jul,
	year = {2026},
    isbn = {9798400726330},
	doi = {10.1145/3803401.3811967},
	pages = {797--798},
    author = {Weichert, James},
title = {Exploring the {AI} {Principles}-to-{Practices} {Gap} with an {Interactive} {AI} {Alignment} {Lab}},
	isbn = {9798400726330},
}

@misc{holmes_critical_2025,
	title = {Critical {Studies} of {Artificial} {Intelligence} and {Education}: {Putting} a {Stake} in the {Ground}},
	shorttitle = {Critical {Studies} of {Artificial} {Intelligence} and {Education}},
	url = {https://www.ssrn.com/abstract=5391793},
	doi = {10.2139/ssrn.5391793},
	urldate = {2026-11-12},
	author = {Holmes, Wayne and Mouta, Ana and Hillman, Velislava and Schiff, Daniel and Laak, Kristjan-Julius and Atenas, Javiera and Bardone, Emanuele and Lochead, Karen and Gonsales, Priscila and Havemann, Leo and Seon, Jennifer and Go, Bokyung and Schreurs, Bieke and Zhgenti, Sopio and Lee, Kyungmee and Bali, Maha and Bialik, Maya and Medina-Gual, Luis and Adhicandra, Iwan and Anwar, Tasneem and Arantes, Janine and Baten, Duuk and Bermudez Macias, Edward and Bowditch, Isobel and Cesaroni, Valeria and Conrad, Kathryn and Cox, Andrew and Eitner, Ande and Gibson, Patricia and Haniya, Samaa and Hau, Daniela and Hogan, Michael and Janakievska, Gordana and Jaris, Julieyana and Johri, Aditya and Karademir, Nermin and Komljenovic, Janja and Kurian, Nomisha and LaRaia, Margaret and Leaton Gray, Sandra and Liu, Xinman and Mavrikis, Manolis and Monett, Dagmar and Mor, Yishay and Nalyvaiko, Oleksii and Neri, Peter and Pajula, Liisi and Parchimowic, Michael and Prinsloo, Paul and Qadir, Junaid and Ruttkamp-Bloem, Emma and Sabourin, Brandon and Salzmann, Anja and Satia, Aasiya and Schleiß, Johannes and Anon, Dilek and Shiohira, Kelly and Soudi, Marwa and Tali Otmani, Fatiha and Tapp Jaksa, Anne and Westermann, Werner and Williamson, Ben and Yeo, Bernice},
	year = {2025},
}

@article{veldhuis_critical_2025,
	title = {Critical {Artificial} {Intelligence} literacy: {A} scoping review and framework synthesis},
	volume = {43},
	issn = {22128689},
	shorttitle = {Critical {Artificial} {Intelligence} literacy},
	url = {https://linkinghub.elsevier.com/retrieve/pii/S2212868924000771},
	doi = {10.1016/j.ijcci.2024.100708},
	language = {en},
	urldate = {2026-11-12},
	journal = {International Journal of Child-Computer Interaction},
	author = {Veldhuis, Annemiek and Lo, Priscilla Y. and Kenny, Sadhbh and Antle, Alissa N.},
	month = mar,
	year = {2025},
	pages = {100708},
}

@article{touretzky_envisioning_2019,
	title = {Envisioning {AI} for {K}-12: {What} {Should} {Every} {Child} {Know} about {AI}?},
	volume = {33},
	copyright = {https://www.aaai.org},
	issn = {2374-3468, 2159-5399},
	shorttitle = {Envisioning {AI} for {K}-12},
	doi = {10.1609/aaai.v33i01.33019795},
	number = {01},
	journal = {Proceedings of the AAAI Conference on Artificial Intelligence},
	author = {Touretzky, David and Gardner-McCune, Christina and Martin, Fred and Seehorn, Deborah},
	month = jul,
	year = {2019},
	pages = {9795--9799},
}

@article{404media_ai_addiction_2026,
    author  = {Koebler, Jason and Maiberg, Emanuel},
    date    = {2026-06-02},
    title   = {Microsoft Wants to 'Make People Addicted' to its New AI Assistant, Internal Documents Reveal},
    journal = {404 Media},
    url     = {https://www.404media.co/microsoft-wants-to-make-people-addicted-to-scout-its-new-ai-assistant-internal-documents-reveal/},
    urldate = {2026-11-21}
}

@book{gray_ghost_2019,
	address = {Boston},
	title = {Ghost {Work}: {How} to {Stop} {Silicon} {Valley} from {Building} a {New} {Global} {Underclass}},
	isbn = {9781328566249},
	shorttitle = {Ghost work},
	publisher = {Houghton Mifflin Harcourt},
	author = {Gray, Mary L. and Suri, Siddharth},
	year = {2019},
}

@misc{crawford_anatomy_2018,
	title = {Anatomy of an {AI} {System}},
	url = {http://www.anatomyof.ai},
	journal = {Anatomy of an AI System},
	author = {Crawford, Kate and Joler, Vladan},
	year = {2018},
}

@book{zuboff_age_2019,
	address = {New York},
	title = {The {Age} of {Surveillance} {Capitalism}: {The} {Fight} for a {Human} {Future} at the {New} {Frontier} of {Power}},
	isbn = {9781610395694},
	shorttitle = {The {Age} of {Surveillance} {Capitalism}},
	publisher = {PublicAffairs},
	author = {Zuboff, Shoshana},
	year = {2019},
}

@article{hackl_ai_2026,
	title = {The {AI} {Literacy} {Heptagon}: {A} {Structured} {Approach} to {AI} {Literacy} in {Higher} {Education}},
	volume = {10},
	shorttitle = {The {AI} literacy heptagon},
	doi = {10.1016/j.caeai.2026.100540},
	language = {en},
	journal = {Computers and Education: Artificial Intelligence},
	author = {Hackl, Veronika and Müller, Alexandra Elena and Sailer, Maximilian},
	month = jun,
	year = {2026},
	pages = {100540},
}

@inproceedings{allen_cap_2026,
	address = {Virtual Event USA},
	title = {{CAP}: {Critical} {AI} {Pedagogy}},
	isbn = {9798400725067},
	shorttitle = {{CAP}},
	doi = {10.1145/3795867.3830976},
	language = {en},
	booktitle = {Proceedings of the 2nd {ACM} {Virtual} {Global} {Computing} {Education} {Conference} {V}.1},
	publisher = {ACM},
	author = {Allen, Becky and Heels, Laura},
	month = nov,
	year = {2026},
	pages = {16--19},
}

@book{hooks_teaching_1994,
	address = {New York},
	title = {Teaching to Transgress: Education as the Practice of Freedom},
	isbn = {9780415908078 9780415908085},
	shorttitle = {Teaching to transgress},
	publisher = {Routledge},
	author = {hooks, bell},
	year = {1994},
}

@article{salac_how_2025,
	title = {How {Economically} {Marginalized} {Adolescents} of {Color} {Negotiate} {Critical} {Pedagogy} in a {Computing} {Classroom}},
	volume = {25},
	issn = {1946-6226},
	doi = {10.1145/3702330},
	language = {en},
	number = {1},
	journal = {ACM Transactions on Computing Education},
	author = {Salac, Jean and Armstrong, Lena and Kivuva, F. Megumi and Everson, Jayne and Ko, Amy J.},
	month = mar,
	year = {2025},
	pages = {1--29},
}

@inproceedings{mayhew_critical_2023,
	address = {Toronto ON Canada},
	title = {Critical {Pedagogy} in {Practice} in the {Computing} {Classroom}},
	isbn = {9781450394314},
	url = {https://dl.acm.org/doi/10.1145/3545945.3569840},
	doi = {10.1145/3545945.3569840},
	language = {en},
	urldate = {2026-11-21},
	booktitle = {Proceedings of the 54th {ACM} {Technical} {Symposium} on {Computer} {Science} {Education} {V}. 1},
	publisher = {ACM},
	author = {Mayhew, Eric J. and Patitsas, Elizabeth},
	month = mar,
	year = {2023},
	pages = {1076--1082},
}

@inproceedings{johnson_integrating_2026,
	address = {St. Louis MO USA},
	title = {Integrating {Critical} {Pedagogy} into {Undergraduate} {Software} {Design}},
	isbn = {9798400722554},
	doi = {10.1145/3770761.3777170},
	language = {en},
	booktitle = {Proceedings of the 57th {ACM} {Technical} {Symposium} on {Computer} {Science} {Education} {V}.2},
	publisher = {ACM},
	author = {Johnson, Aiden and Peterson Rajalingam, Aurelia and Padiyath, Aadarsh and Salac, Jean},
	month = feb,
	year = {2026},
	pages = {1381--1382},
}

@book{giroux_critical_2020,
	address = {London},
	edition = {2nd ed},
	title = {On {Critical} {Pedagogy}},
	isbn = {9781350144972 9781350144996},
	language = {eng},
	publisher = {Bloomsbury Publishing Plc},
	author = {Giroux, Henry A.},
	year = {2020},
}

@misc{fox_ACRL,
	author = {Violet Fox},
	title = {{A}{I} {R}efusal in {L}ibraries: {A} {S}tarter {G}uide --- acrlog.org},
	howpublished = {\url{ https://acrlog.org/2025/06/11/ai-refusal-in-libraries-a-starter-guide/}},
	year = {2025},
	note = {[Accessed 23-11-2026]},
}

@misc{fox_librarian_against,
	author = {Violet Fox},
	title = {{A} {L}ibrarian {A}gainst {A}{I}},
	howpublished = {\url{https://violetbfox.info/against-ai/}},
	year = {2024},
}

@article{fancourt_dailogical_2007,
author = {Fancourt, Nigel},
year = {2007},
month = {January},
pages = {17-36},
title = {The ``Dialogical Teacher'': Should Teachers Express Their Commitments in the Classroom?}
}

@article{kearsley_educational_1998,
	title = {Educational {Technology}: {A} {Critique}},
	volume = {38},
	number = {2},
	journal = {Educational Technology},
	author = {Kearsley, Greg},
	year = {1998},
}

@inproceedings{catanzariti_global_2021,
	address = {Virtual Event USA},
	title = {The {Global} {Labours} of {AI} and {Data} {Intensive} {Systems}},
	isbn = {9781450384797},
	doi = {10.1145/3462204.3481725},
	language = {en},
	booktitle = {Companion {Publication} of the 2021 {Conference} on {Computer} {Supported} {Cooperative} {Work} and {Social} {Computing}},
	publisher = {ACM},
	author = {Catanzariti, Benedetta and Chandhiramowuli, Srravya and Mohamed, Suha and Natarajan, Sarayu and Prabhat, Shantanu and Raval, Noopur and Taylor, Alex S. and Wang, Ding},
	month = oct,
	year = {2021},
	pages = {319--322},
}

@article{muldoon_poverty_2025,
	title = {The poverty of ethical {AI}: impact sourcing and {AI} supply chains},
	volume = {40},
	issn = {0951-5666, 1435-5655},
	shorttitle = {The poverty of ethical {AI}},
	doi = {10.1007/s00146-023-01824-9},
	language = {en},
	number = {2},
	journal = {AI \& SOCIETY},
	author = {Muldoon, James and Cant, Callum and Graham, Mark and Ustek Spilda, Funda},
	month = feb,
	year = {2025},
	pages = {529--543},
}

@article{perrigo_inside_2026,
	title = {Inside {Facebook}'s {African} {Sweatshop}},
	url = {https://time.com/6147458/facebook-africa-content-moderation-employee-treatment/},
	language = {en},
	journal = {TIME},
	author = {Perrigo, Billy},
	month = jan,
	year = {2026},
}

@article{dzieza_laid-off_2026,
	title = {The {Laid}-off {Scientists} and {Lawyers} {Training} {AI} to {Steal} {Their} {Careers}},
	url = {https://nymag.com/intelligencer/article/white-collar-workers-training-ai.html},
	language = {en},
	journal = {New York Magazine},
	author = {Dzieza, Josh},
	month = mar,
	year = {2026},
}

@misc{dal_map,
	title = {Data {Annotation} and {Labeling} {Map}},
	url = {https://www.ai-materiality-map.org/data-workers/},
    year= {2026}
}

@book{broussard_artificial_2018,
	title = {Artificial {Unintelligence}: {How} {Computers} {Misunderstand} the {World}},
	isbn = {9780262346733},
	shorttitle = {Artificial {Unintelligence}},
	doi = {10.7551/mitpress/11022.001.0001},
	language = {en},
	publisher = {The MIT Press},
	author = {Broussard, Meredith},
	month = apr,
	year = {2018},
}

\end{document}